\documentclass[12pt,draftcls,onecolumn]{IEEEtran}
\usepackage[caption=false, font=footnotesize]{subfig}
\usepackage[noadjust]{cite}
\usepackage{amsmath,amssymb,amsfonts}
\usepackage{algorithmic}
\usepackage{graphicx}
\usepackage{algorithm,algorithmic}
\usepackage{hyperref,xcolor}
\hypersetup{hidelinks=true}
\usepackage{textcomp}
\def\BibTeX{{\rm B\kern-.05em{\sc i\kern-.025em b}\kern-.08em
		T\kern-.1667em\lower.7ex\hbox{E}\kern-.125emX}}
\usepackage{balance}

\newtheorem{theorem}{Theorem}[section]
\newtheorem{lemma}{Lemma}[section]
\newtheorem{definition}{Definition}[section]
\newtheorem{assumption}{Assumption}[section]
\newtheorem{remark}{Remark}[section]

\allowdisplaybreaks
\begin{document}

	\title{Online Distributed Optimization With Limited Communication Data Rate, Part II: Zeroth-Order Optimization and Dynamic Probabilistic Quantization}

	\author{
		Songquan Yao,~\IEEEmembership{}
		Siyu Xie,~\IEEEmembership{}
		and Tao Li,~\IEEEmembership{Senior Member, IEEE} 
		\thanks{This work was supported by Natural Science Foundation of China
			under Grant No. 62673473, and the Sichuan Science and Technology Program under Grant 2025ZNSFSC1511. Corresponding author: Siyu Xie.}
		\thanks{Songquan Yao is with the Institute of Systems Science, Academy of Mathematics and Systems Science, Chinese Academy of Sciences, Beijing 100190, China (e-mail: songquanyao@amss.ac.cn).}
		\thanks{Siyu Xie is with the School of Aeronautics and Astronautics, University of Electronic Science and Technology of China, Chengdu 611731, China (e-mail: syxie@uestc.edu.cn).}
		\thanks{Tao Li is with the Key Laboratory of Management, Decision and Information Systems, Institute of Systems Science, Academy of Mathematics and Systems Science, Chinese Academy of Sciences, Beijing 100190, China, and also with the School of Mathematical Sciences, University of Chinese Academy of Sciences, Beijing 100149, China (e-mail: litao@amss.ac.cn).}
	}

	\markboth{Journal of \LaTeX\ Class Files, DECEMBER~2026}{Shell \MakeLowercase{\textit{et al.}}: Bare Demo of IEEEtran.cls for IEEE Journals}
	\date{\today}
	
	\maketitle
	
	\fontsize{12pt}{13pt}\selectfont
	\begin{abstract}
	We investigate online distributed optimization problems under bandit feedback and dynamic probabilistic quantization. The companion paper (\cite{72}) proposes a deterministic differential encoding-decoding scheme under exact gradient feedback. Note that the unavailability of gradient information of local loss functions and the large accumulated quantization error caused by fixed quantization intervals are two main bottlenecks in real-world applications. To address these issues, we propose an algorithm. Inspired by a variance reduction mechanism, we develop a gradient estimator for online optimization that effectively reduces estimation variance. Meanwhile, we design a dynamic probabilistic quantizer that achieves lower quantization  variance and higher precision compared to the existing unbiased encoding-decoding strategies with the same quantization interval length. Furthermore, we establish the unsaturation property of the proposed quantizers and the sublinearity of the dynamic regret of the proposed algorithm. A numerical experiment demonstrates that the proposed algorithm achieves lower dynamic regret than the baseline algorithm.
	\end{abstract}
	\vskip 2mm
	\fontsize{12pt}{13pt}\selectfont
	\vskip 2mm
	\section{Introduction}
	Online distributed optimization has a wide range of applications, including distributed network parameter estimation (\cite{30}). In the distributed network parameter estimation problem, all agents need to cooperatively estimate unknown parameters from real-time data streams with noise, while avoiding transmitting raw data to a fusion center. At each time step, agents update their local estimates based on current observations and seek to track the global optimal solution by exchanging information over the network.
	
	
	
	Depending on the type of constraint set, online distributed optimization problems can be categorized into unconstrained and constrained variants. Some studies have addressed unconstrained online distributed optimization problems (\cite{5}-\cite{57}). Existing literature on constrained online distributed optimization algorithms is summarized as follows. Yao et al. (\cite{31}) and Li et al. (\cite{19}) studied online distributed optimization problems with constraint sets and coupled inequality constraints, respectively, and they proved the sublinearity of the regret of their proposed algorithms. Yan et al. (\cite{21}), Ma et al. (\cite{46}), and Carnevale et al. (\cite{66}) designed an online distributed gradient descent algorithm,  an online distributed alternating direction method of multipliers algorithm, and an online distributed optimization algorithm with adaptive momentum. Dong et al. (\cite{44}) further considered Byzantine robustness and developed a Byzantine-robust online distributed gradient descent algorithm.
	
	The above literature required exact gradients and state information. In practical situations, nodes often face two types of constraints at the same time. The first is the unavailability of gradient information. Nodes can only observe the loss corresponding to the chosen action under bandit feedback. In this scenario, zeroth-order optimization should be utilized to design gradient estimators. The second is limited communication bandwidth. Nodes cannot exchange exact states, and limited communication data rate should be considered. These constraints increase the difficulty of tracking the global optimal solution. Therefore, it is critical to consider zeroth-order optimization and limited communication data rate simultaneously.
	
	To tackle the unavailability of gradient information, existing studies only utilize function values to design gradient estimators. Flaxman et al. (\cite{51}) introduced zeroth-order gradient estimation into online convex optimization for the first time, and proposed an online gradient descent algorithm based on one-point feedback, achieving a static regret of $O(T^{3/4})$. One-point estimation only uses a single function value, and its variance is large. To solve this problem, Duchi et al. (\cite{60}) and Agarwal et al. (\cite{61}) introduced two-point feedback based on the difference of two function values, effectively reducing the gradient variance. Their proposed algorithms achieved static regrets of $O(\sqrt{T})$ and $O(\log T)$, respectively. In the distributed setting, Wang et al. (\cite{62}) combined the one-point gradient estimator and the push-sum mechanism, and proved the sublinearity of the individual regret of their proposed algorithm. Yi et al. (\cite{63}) proposed a distributed primal-dual algorithm with one-point and two-point feedback to solve time-varying coupled inequality constraints. Inoue et al. (\cite{64}) considered two-point feedback and communication delays, and proved the sublinearity of the dynamic regret of their proposed algorithm. 
	
	Meanwhile, limited communication bandwidth prevents nodes from exchanging exact state information, which motivates research on  quantized distributed optimization. Existing literature mainly uses two types of quantizers. One type is deterministic quantizers. Pu et al. (\cite{32}) designed a refined distributed optimization algorithm. Xie et al. (\cite{10}) and Wang et al. (\cite{14}) designed distributed algorithms for constrained online distributed optimization and online quantile regression problems, respectively. The other type is probabilistic quantizers. Yuan et al. (\cite{11}) and Zhang et al. (\cite{12}) used random quantizers in their algorithm design, and their proposed algorithms can converge to the global optimal solution and a neighborhood of the global optimal solution, respectively. Different from the standard one-point feedback, we consider two-point feedback and allow the loss function to be evaluated twice at each round to derive a gradient estimator with lower variance. The above works made progress on quantizer design, performance metrics, and graph assumption relaxation. However, the following limitations may exist:

	\begin{enumerate}
		\item The design of existing quantizers faces three main limitations. First, some designed encoding-decoding strategies require an infinite number of bits for encoding or decoding. This limits their practical applications. Second, most existing works adopt probabilistic or deterministic quantizers with fixed quantization intervals. These quantizers face a dilemma in non-stationary environments. Large intervals lead to high steady-state errors, while small intervals increase the risk of quantizer saturation, potentially causing signal distortion and even algorithm divergence. Third, deterministic quantizers map smooth gradients into steps. This can introduce visible color bands in image processing. In contrast, probabilistic quantizers convert harsh color bands into random noise imperceptible to the human eye, yielding more natural visual transitions.
	
	\item Most existing studies on online distributed zeroth-order optimization consider one-point feedback, and the variance of one-point feedback is large. Other works consider two-point feedback to reduce the variance, but do not consider changes in the loss function between adjacent time steps or the quantized communication setting.
	
    \item Most existing studies on online quantized distributed optimization focus on static regret. This performance metric does not reflect how well these algorithms track time-varying optimal solutions.
	
\end{enumerate}
    Probabilistic quantizers have many applications in the real world, but there are still many situations where deterministic quantizers perform better than their probabilistic counterparts. Deterministic quantizers are investigated in the companion paper (\cite{72}). The companion paper (\cite{72}) addresses the challenge of limited communication bandwidth by developing a deterministic differential encoding–decoding scheme for finite-bit communication when agents have access to exact gradients. We extend the study to settings where agents can evaluate their local objective functions but cannot access exact gradients, and jointly design a zeroth-order gradient estimator and a dynamic probabilistic quantizer to address both challenges. The main contributions are summarized as follows:
	
	\begin{enumerate}
	\item 
	We propose an online zeroth-order Push–Pull algorithm with dynamic probabilistic quantization for constrained online distributed optimization with limited communication data rate. Specifically, the Push–Pull mechanism is employed for distributed gradient tracking over directed communication networks, while a projection operator ensures the feasibility of the decision variables. By incorporating dynamic probabilistic quantization into the information exchange process, the proposed algorithm supports finite-rate communication.
	
	\item 
	To overcome the limitations of existing quantizer designs, we develop a dynamic probabilistic quantizer with time-varying quantization intervals. Compared with the fixed-interval quantization scheme in \cite{31}, the proposed design adapts the quantization intervals over time, alleviating the trade-off between quantization accuracy and saturation in non-stationary environments. Moreover, compared with the quantization scheme in \cite{12}, the proposed quantizer achieves lower quantization variance under the same quantization interval length, thereby reducing the uncertainty introduced by limited communication data rate.
	
	\item 
	To mitigate the high variance associated with one-point gradient estimation, we adopt a two-point zeroth-order estimator and introduce a recursive difference structure that exploits gradient estimates across consecutive rounds. Unlike offline optimization, the time-varying loss functions in online settings introduce additional temporal variation and dependencies between historical gradient estimation errors and current iterates, posing challenges to dynamic regret analysis. To address these challenges, we develop a tailored dynamic regret analysis by exploiting conditional unbiasedness and temporal error decomposition to control the accumulated effects of historical gradient estimation errors while accounting for their dependence on current iterates. In contrast to DZOVR (\cite{52}), which combines two-point estimation with momentum-based variance reduction for offline stochastic optimization, our approach explicitly accounts for the temporal variation of loss functions in online environments.
	
	\item 
	We establish explicit lower bounds on the quantization levels that guarantee the unsaturation of the proposed quantizers. Furthermore, by analyzing the combined effects of quantization errors, gradient estimation errors, and temporal variations in the loss functions and optimal solutions, we derive an expected dynamic regret bound for the proposed algorithm. Under suitable conditions on the algorithm parameters and temporal variation measures, this bound guarantees sublinear expected dynamic regret, demonstrating the theoretical effectiveness of the proposed algorithm in non-stationary environments.
	
	\end{enumerate}
	
	The remainder of this paper is organized as follows. Section 2 formulates the online distributed optimization problem. Section 3 presents the dynamic probabilistic quantizer designed in this work and proposes an online constrained Push-Pull algorithm based on dynamic probabilistic quantization. Section 4 provides a numerical simulation and the corresponding analysis. Finally, Section 5 concludes the paper and discusses future research directions.
	
	Notations: $\otimes$: Kronecker product; $\|\cdot\|$: matrix 2-norm; $A^T$: The transpose of matrix $A$; $\rho(A)$: The spectral radius of $A$; $\mathbb{R}^n$: $n$-dimensional Euclidean space; $\mathbb{E}(\xi)$: The expectation of random variable $\xi$; $I$: Identity matrix of some dimension; $\textbf{1}$: Vector with all ones of some dimension; $\mathcal{P}_\mathcal{X}(\cdot)$: Projection on constraint set $\mathcal{X}$; $\mathbb{Z}^{+}$: Set of Positive integers; $col(\cdot)$: $col(x)=[x_1^T,\cdots,x_n^T]^T,$ if $x=[x_1,\cdots,x_n]$.

	\section{Problem formulation}
	We consider two communication networks with $N$ nodes, respectively. Every node has the capabilities of data collection, data processing and information interaction. Over these networks, we study the following time-varying constrained distributed optimization problem:
	\begin{align}\label{q}
		\min_{x\in \mathcal{X}}f_t(x)=\sum_{i=1}^Nf_{i,t}(x),
	\end{align}
	where $t=1,...,T$, $\mathcal{X}\subseteq \mathbb{R}^m$, and $f_{i,t}$ is the local objective function of node $i$ at time step $t$, which is denoted as $x_{t}^*=\arg\min_{x\in \mathcal{X}}f_{t}(x)$. It is the optimal solution at time step $t$.
	
	
	Given a nonnegative matrix $A=[a_{ij}]_{N\times N}$, we define $G_A=(V,E_A)$, where 
	$V=\{1,2,\cdots,$\\
	$N\}$ and $E_A$ is the set of edges. Each element in $E_A$ can be expressed by a pair $(i,j)$, where $i,j\in V$. $(i,j)\in E_A$ if and only if $a_{ij}>0$. $G_A$ is induced by $A$. If $(i,j)\in E_A$, then node $j$ is an out-neighbor of node $i$. A graph is called strongly connected if and only if for any pair of distinct nodes, there is a directed path between them.
	
	\begin{definition}(\cite{2})
		Let $\{x_{i,t},t=1,2,\cdots,T,i=1,2,\cdots,N\}$ be the decision series of an online distributed optimization algorithm. The dynamic regret is defined as $$R_T^D=\sum_{i=1}^N\sum_{t=1}^T f_t(x_{i,t})-f_t(x_t^*),$$ where $x_t^*=\arg\min_{x\in\mathcal{X}} f_t(x)$, and $T$ is the time horizon.
	\end{definition}
	
	For optimization problem (\ref{q}), we need the assumptions as follows.
	\begin{assumption}\label{B1}
		The constraint set $\mathcal{X}$ of the optimization problem (\ref{q}) is a bounded, convex, and closed set. Specifically, there exists a positive constant $D$ such that for any $x\in \mathcal{X}$, we have $\|x\|\leq D$.
	\end{assumption}
	
	\begin{assumption}\label{B2}
		There exists a positive constant $M$, such that for any $t\in \mathbb{Z}^{+}$, $i\in \{1,2,\cdots,N\}$, and $x\in \mathcal{X}$, we have $\|\nabla f_{i,t}(x)\|\leq M$.
	\end{assumption}
	
	\begin{assumption}\label{AS1}
		For any $t=1,...,T$, and $i=1,...,N$, $f_{i,t}(x)$ is differentiable and $L$-smooth, i.e., there exists $L>0$, such that
		\begin{align}\label{LC}
			\|\nabla f_{i,t}(x)-\nabla f_{i,t}(y)\|\leq L\| x-y\|, \quad  \forall x,y\in \mathcal{X}.
		\end{align}
	\end{assumption}
	
	\begin{assumption}\label{AS2}
		For any $t=1,...,T$, and $i=1,...,N$, $f_{i,t}(x)$ is a $\mu$-strongly convex function, i.e., there exists $\mu>0$, for any $x,y\in \mathcal{X}$, we have
		\begin{align}\label{Sconvex}
			f_{i,t}\left(y\right)-f_{i,t}\left(x\right)\geq\nabla f_{i,t}\left(x\right)^T\left(y-x\right)+\frac{\mu}{2}\Vert x-y\Vert^2.
		\end{align}
	\end{assumption}
    Assumptions \ref{B1}–\ref{AS2} are widely adopted in the literature on constrained online distributed optimization problems (\cite{18}, \cite{31}, \cite{8}).
	
	\vspace{-8pt}
	\section{Main results}
	\subsection{Algorithm parameter design}
	The online constrained zeroth-order Push-Pull algorithm based on probabilistic quantization proceeds as follows:
	\begin{align}
    	y_{i,t}&=\sum_{i=1}^N c_{ij}Q_{2,t}(y_{j,t-1})+m_{i,t}-m_{i,t-1},\label{algorithm1}\\
    	x_{i,t+1}&=\mathcal{P}_\mathcal{X}\Bigg[\sum_{i=1}^N r_{ij}Q_{1,t}(x_{j,t})-\alpha y_{i,t}\Bigg],\label{algorithm2}\\
    	m_{i,t+1}&=\hat{\nabla}_2 f_{i,t+1}(x_{i,t+1},u_{i,t+1},\delta_{t+1})+(1-\beta)(m_{i,t}-\hat{\nabla}_2 f_{i,t}(x_{i,t},u_{i,t},\delta_{t})),\label{algorithm3}
    \end{align}
	where $\alpha>0$ and $\beta\in (0,1)$ are the step sizes, ${c_{ij}},{r_{ij}} \geq 0$, $i,j\in \{1,2,\cdots,N\}$, $\hat{\nabla}_2 f_{i,t}(x_{i,t},u_{i,t},$\\$\delta_t)=\frac{d}{2\delta_t}(f_{i,t}(x_{i,t}+\delta_t u_{i,t})-f_{i,t}(x_{i,t}-\delta_t u_{i,t}))u_{i,t},$ $\delta_t>0$, and $u_{i,t}$ is independent and identically distributed according to a uniform distribution. Every communication channel is noiseless. The definitions of $Q_{1,t}$ and $Q_{2,t}$ are $Q_{1,t}(x)=Q(K_1,h_t^{(1)})(x)$ and $Q_{2,t}(x)=Q(K_2,h_t^{(2)})(x)$, respectively. For any given $x=(x_1,\cdots,x_N)^T\in \mathbb{R}^N$, where $q(K,h)$ is
	\begin{align}\label{quantizer}
		q(K,h)(x)=
		\begin{cases}
			K & x>K,\\
			\lceil{\frac{x}{h}}\rceil h & -K\leq x\leq K, 
			w.p.\quad (1-(\lceil{\frac{x}{h}}\rceil-\frac{x}{h})^2)/2,\\
			\lfloor{\frac{x}{h}}\rfloor h+\frac{h}{2} & -K\leq x\leq K,			w.p.\quad (1-(\lceil{\frac{x}{h}}\rceil-\frac{x}{h})^2)/2,\\
			\lfloor{\frac{x}{h}}\rfloor h & -K\leq x\leq K, w.p.\quad (\lceil{\frac{x}{h}}\rceil-\frac{x}{h})^2,\\
			-K & x<-K.
		\end{cases}
	\end{align}
	
    At time step $t$, for any agent $j$, $Q_{1,t}(x_{j,t})$ and $Q_{2,t}(y_{j,t})$ will be sent to their neighbors. Among these, the dynamic quantization interval lengths $h_t^{(1)}$ and $h_t^{(2)}$ are crucial for ensuring that the error can converge to zero with limited communication data rate. We now impose the following assumption on the network.
	
	\begin{assumption}\label{AS3}
		Networks $G_{\hat R}$ and $G_{\hat C}$ are strongly connected graphs, which are induced by matrices $
		\hat R$ and $\hat C$, respectively.  $\hat R=[r_{ij}]_{N\times N}$ is a row-stochastic matrix, and $\hat C=[c_{ij}]_{N\times N}$ is a column-stochastic matrix, i.e., $\sum_{j=1}^N r_{ij}=1, \sum_{i=1}^N c_{ij}=1, \forall i\in V.$
	\end{assumption}
	
	
	For each $i\in V$, node $i$ transmits $x_{i,t}$ to its out-neighbor $j$ in $G_{\hat R}$, and node $j$ transmits $y_{j,t}$ to its out-neighbor in $G_{\hat C}$.
	\begin{remark}
		If $x\in\mathbb{R}^d$ satisfies $\|x\|_\infty\leq K_x+\frac{1}{2}$, the quantizer $Q_{K_x}$ is unsaturated, then we have $\|Q_{K_x}(x)-x\|_\infty\leq \frac{1}{2}$; otherwise, the quantizer $Q_{K_x}$ is saturated. Similarly, if  $\|x\|_\infty\leq K_y+\frac{1}{2}$, the quantizer $Q_{K_y}$ is unsaturated, and we have $\|Q_{K_y}(x)-x\|_\infty\leq \frac{1}{2}$; otherwise, the quanizer $Q_{K_y}$ is saturated. Once saturation occurs, the quantizer no longer outputs a value close to the true value but rather a clipped value. In this case, the information received by the decoder is severely distorted, and the recursive estimation based on such distorted information is likely to fail, resulting in the error failing to converge to zero or even diverging.
	\end{remark}
	\begin{remark}
		Unbiased quantizers (e.g., \cite{12}) have large variance and require infinite bits, while our biased quantizer yields smaller variance and higher accuracy.
	\end{remark}
	
	We rewrite (\ref{algorithm1})-(\ref{algorithm3}) as the following compact form:
	\begin{align}
		y_{t}&=CQ'_{2,t}(y_{j,t-1})+m_{t}-m_{t-1},\label{compact1}\\
		x_{t+1}&=\mathcal{P}_\mathcal{X}\Bigg[RQ'_{1,t}(x_{t})-\alpha y_{t}\Bigg],\label{compact2}\\
		m_{t+1}&=\hat{\nabla}_2 f_{t+1}(x_{t+1})+(1-\beta)(m_{t}-\hat{\nabla}_2 f_{t}(x_{t})),\label{compact3}
	\end{align}
	where $x_t=col\{x_{i,t}\}_{i=1}^N$, $y_t=col\{y_{i,t}\}_{i=1}^N$, $\nabla f_t(x_t)=col\{\nabla f_{i,t}(x_{i,t})\}_{i=1}^N$, $Q'_{1,t}(x_t)=$\\$col\{Q_{1,t}(x_{i,t})\}_{i=1}^N$, $Q'_{2,t}(y_t)=col\{Q_{2,t}(y_{i,t})\}_{i=1}^N$, $R=\hat R\otimes I\in \mathbb{R}^{Nm\times Nm}$, $C=\hat C\otimes I\in \mathbb{R}^{Nm\times Nm}$, $m_t=col\{m_{1,t},\cdots,m_{N,t}\}$, and $\hat{\nabla}_2 f_t(x_t)=col\{\hat{\nabla}_2 f_{1,t}(x_{1,t},u_{1,t},\delta_t),\cdots,\hat{\nabla}_2 f_{N,t}(x_{N,t},u_{N,t},\delta_t)\}$.
	
	
	
	Now, we give the conditions on the length of quantization intervals to let the quantizers to be unsaturated, including the requirements on the number of bits and the quantization interval lengths.
	
	\begin{theorem}\label{theorem1}
		Let
		\[
		L_y=\Lambda(\|\hat{u}\|+1)\|y_1\|+\frac{4dL+4\|C\|NmC_2+2\|m_1-\hat{\nabla}_2f_1(x_1)\|}{1-\gamma},
		\]
		where $\pi^T \hat R=\pi^T$. Suppose that Assumptions
		\ref{B1}, \ref{B2}, \ref{AS2}, and \ref{AS3} hold, and let
		$h_t^{(1)}=C_1/t$ and $h_t^{(2)}=C_2/t^2$, where
		$C_1$ and $C_2$ are known positive constants. If $K_1$ and $K_2$
		satisfy
		\begin{align}
			K_1 &\geq \max\left\{D,\max_{i\in V}\|x_{i,1}\|\right\},
			\label{theorem1.1}\\
			K_2 &\geq \max\left\{L_y,\max_{i\in V}\|y_{i,1}\|\right\},
			\label{theorem1.2}
		\end{align}
		then the quantizers remain unsaturated for all time steps.
	\end{theorem}
	
	\begin{IEEEproof}
		We need to prove that under (\ref{theorem1.1}) and (\ref{theorem1.2}), quantizers are unsaturated. According to (\ref{algorithm1}), the definition of projection operator, and Assumption \ref{B1}, we have $\|x_{i,t}\|\leq \max\{D,$\\$\max_{i=1}^N\|x_{i,1}\|\}$, $t=1,2,\cdots,T$. By the properties of the infinite norm of vector, we have $\|x_{i,t}\|_\infty \leq \|x_{i,t}\|\leq \max\{D,\max_{i=1}^N\|x_{i,1}\|\}$. From (\ref{theorem1.1}), we have $\|x_{i,t}\|_\infty \leq K_1$, then the quantizer $Q_{1,t}$ is unsaturated. From (\ref{compact3}), we have 
		\begin{align}
			m_t=\hat{\nabla}_2f_{t}(x_{t})+(1-\beta)^{t-1}(m_1-\hat{\nabla}_2 f_{1}(x_{1})),\label{1.5}
		\end{align}
		from (\ref{1.5}), we know that
		\begin{align*}
			m_{t+1}-m_t=\hat{\nabla}_2f_{t+1}(x_{t+1})-\hat{\nabla}_2f_{t}(x_{t})+((1-\beta)^{t}-(1-\beta)^{t-1})(m_1-\hat{\nabla}_2f_{1}(x_{1})).
		\end{align*}
		We define $s_{t+1}=\hat{\nabla}_2 f_{t+1}(x_{t+1})-\hat{\nabla}_2 f_t(x_t)+C(Q'_{2,t}(y_t)-y_t)+((1-\beta)^{t}-(1-\beta)^{t-1})(m_1-\hat{\nabla}_2f_{1}(x_{1}))$, and rewrite (\ref{compact1}) as $$y_{t+1}=Cy_t+s_{t+1}.$$Then, we can easily know that 
		\begin{eqnarray}
			y_{t+1}=C^ty_1+\sum_{l=2}^{t+1} C^{t+1-l}s_l.\label{1.1}
		\end{eqnarray}
		From Abel transformation and substituting $s_{t+1}=\hat{\nabla}_2 f_{t+1}(x_{t+1})-\hat{\nabla}_2 f_t(x_t)+C(Q'_{2,t}(y_t)-y_t)+((1-\beta)^{t}-(1-\beta)^{t-1})(m_1-\hat{\nabla}_2f_{1}(x_{1}))$ into (\ref{1.1}), we have 
		\begin{align}
			\|y_{t+1}\|\leq& \sum_{l=1}^t \|C^{t-l}-C^{t-l+1}\|\Bigg(\|\hat{\nabla}_2 f_l(x_l)\|+\|\hat{\nabla}_2 f_1(x_1)\|+\sum_{k=1}^{l} \|C\|\|Q'_{2,k}(y_k)-y_k\|\notag\\
			&+\|m_1-\hat{\nabla}_2f_1(x_1)\|\Bigg)+\|C^t\|\|y_1\|,\label{1.2}
		\end{align}
		where $C^0:=I$.
		
		Next, we use mathematical induction to prove that when $K_2$ fulfills (\ref{theorem1.2}), the quantizer $Q_{2,t}$ is unsaturated. Consider $t=1$, we have $\|y_{i,1}\|\leq \max_{i\in V}\|y_{i,1}\|\leq K_2$, Thus, $Q_{2,t}$ is unsaturated when $t=1$. Now suppose that for $t=1,2,\cdots,k$, the quantizers are unsaturated, we need to show that they remain unsaturated when $t=k+1$, thereby completing the proof by induction. At this time, we have 
		\begin{eqnarray}
			\|Q'_{2,t}({y_t})-y_t\|\leq \frac{NmC_2}{t^2}, t=1,2,\cdots,k.\label{1.3}
		\end{eqnarray}
		Substituting (\ref{1.3}) into (\ref{1.2}), and from Lemma \ref{lemma1} and Assumption \ref{B2}, we have 
		\begin{align}
			\|y_{k+1}\| \leq&  \|\hat{u}\|\|y_1\|+\Lambda \gamma^t\|y_1\|+\sum_{l=1}^t(\gamma^{t-l}+\gamma^{t-l+1})\Bigg(2dL+\sum_{k=1}^{l-1}\frac{\|C\|NmC_2}{k^2}\notag\\
			&+\|m_1-\hat{\nabla}_2f_1(x_1)\|\Bigg)\notag\\
			\leq& \Lambda(\|\hat{u}\|+1)\|y_1\|+\frac{4dL+4\|C\|NmC_2+2\|m_1-\hat{\nabla}_2f_1(x_1)\|}{1-\gamma}.\label{1.4}
		\end{align}
		We know that $\|y_{i,k+1}\|_\infty \leq \|y_{i,k+1}\|\leq \|y_{k+1}\|$, and from (\ref{1.4}), we know that $\|y_{i,k+1}\|_\infty \leq L_y\leq K_2.$
		Thus, the quantizer $Q_{2,t}$ is unsaturated when $t=k+1$, and when (\ref{theorem1.1}) and (\ref{theorem1.2}) hold, both quantizers are unsaturated. Thus, we complete the proof.
	\end{IEEEproof}
	\begin{remark}
		With an appropriate choice of $h_t^{(1)}$ and $h_t^{(2)}$, we prove that both quantizers remain unsaturated with limited communication data rate.
	\end{remark}
	\subsection{Dynamic regret analysis}
	Now, we give the following theorem about the upper bound of the dynamic regret. Denote $\hat{u}=(u\textbf{1}^T)\otimes I$ and $u$ fulfills
	$\hat Cu=u$. Denote $e_t=Q'_{1,t}(x_t)-x_t$, $\epsilon_t=\mathcal{P}_\mathcal{X}\{RQ'_{1,t}(x_t)-\alpha y_t\}-RQ'_{1,t}(x_t),$ and $\hat{x}_t=\textbf{1}\otimes \bar{x}_t,$ where $ \bar{x}_t=\sum_{i=1}^N \pi_ix_{i,t}$. Denote $m_{i,t}'$ fulfills $m_{i,t}'=\hat{\nabla}_2 f_{i,t}(\overline{x}_t)+(1-\beta)(m_{i,t-1}'-\hat{\nabla}_2 f_{i,t-1}(\overline{x}_{t-1})),$ and $m_{i,1}'=\hat{\nabla}_2 f_{i,1}(\overline{x}_{1},u_{i,1},\delta_1)$.
	\begin{theorem}\label{theorem3}
Suppose that the conditions of Theorem \ref{theorem1}
and Assumption \ref{AS1} hold. Let $\alpha=\frac{C_3}{\sqrt{T}}$ and $C_2\leq \frac{1}{\sqrt{T}}$. Then, for algorithm (\ref{algorithm1})-(\ref{algorithm3}),
		the expected dynamic regret satisfies
		\begin{align*}
			&\mathbb{E}(R_T^D)\\
			\leq{}&
			MN\Bigg(\frac{\Lambda D}{1-\gamma}+\frac{\Lambda}{1-\gamma}\Bigg(\frac{41m\|R\|C_1(1+\ln{T})}{54}+C_3L_y\sqrt{T}\Bigg)+\frac{41N\Lambda C_1m}{54(1-\gamma)}\Bigg)\notag\\
			&+\frac{N}{\pi^Tu}\Bigg[\frac{\sum_{i=1}^N \|x_{i,1}-x_1^*\|^2\sqrt{T}}{2C_3}+L_yP_T+\frac{41mC_1D\sqrt{T}(1+\ln{T})}{54C_3}+\frac{41mC_1L_y(1+\ln{T})}{108}\notag\\
			&+\frac{13mC_1^2\sqrt{T}}{72C_3}+(L_y\|R\|+2D\pi^TuNL+4DmM\pi^Tu\sqrt{N})\Bigg[\frac{\Lambda D}{1-\gamma}+\frac{\Lambda}{1-\gamma}\notag\\
			&\times\Bigg(\frac{41m\|R\|C_1(1+\ln{T})}{54}+C_3L_y\sqrt{T}\Bigg)+\frac{41N\Lambda C_1m}{54(1-\gamma)}\Bigg]+C_3L_y^2\sqrt{T}\notag\\
			&+2D\Lambda \|\hat\pi\| \|y_1\|/(1-\gamma)+2D\|\hat\pi\|\|\hat{u}\|\frac{41N\sqrt{T}m}{54}\notag\\
			&+\Lambda\|\hat\pi\|\Bigg(2DV_T+(2\Lambda(2DL+2mM\sqrt{N})+2mM\sqrt{N}/(1-\gamma))\Bigg(\frac{D}{1-\gamma}\notag\\
			&+\frac{41m\|R\|C_1(1+\ln{T})+54C_3L_y\sqrt{T}}{54(1-\gamma)}+\frac{41NC_1m}{54(1-\gamma)}\Bigg)+4D\sqrt{N}L\sum_{t=1}^T \delta_t\notag\\
			&+2D\|C\|\frac{41N\sqrt{T}m}{54}\Bigg)/(1-\gamma)+2m\sqrt{N}M\|\hat\pi\|\Lambda P_T/(1-\gamma)^2+\frac{3DP_T\sqrt{T}}{C_3}\notag\\
			&+2D\Lambda \|\hat\pi\|\mathbb{E}(\|m_1-\hat{\nabla}_2f_{1}(x_{1})\|)/(1-\gamma)\Bigg]+2LN\sum_{t=1}^T \delta_t\notag\\
			&+\frac{2ND}{\beta}
			\sum_{i=1}^N
			\mathbb{E}\left[
			\left\|
			m_{i,1}
			-\hat{\nabla}_2 f_{i,1}
			(x_{i,1},u_{i,1},\delta_1)
			\right\|
			\right].
		\end{align*}
		Here, $P_T=\sum_{t=1}^{T-1}\|x_{t+1}^*-x_t^*\|$ 
		denotes the path length, and $$V_T=\sum_{t=2}^{T}\left(
		\sum_{i=1}^N
		\left[
		\sup_{x\in\mathcal X}
		\|\nabla f_{i,t}(x)-\nabla f_{i,t-1}(x)\|
		\right]^2
		\right)^{1/2}$$ measures the temporal variation of the gradients.
	\end{theorem}

	\begin{IEEEproof}
		From (\ref{algorithm1}) and (\ref{quantizer}), we have
		\begin{align}
			&\sum_{i=1}^N \pi_i\|x_{i,t+1}-x_{t+1}^*\|^2\notag\\
			\leq& \sum_{i=1}^N \pi_i\Bigg(\Bigg\|\sum_{j=1}^N r_{ij}x_{j,t}-{\alpha} {y}_{i,t}-x_{t+1}^*\Bigg\|^2+2\sum_{j=1}^N r_{ij}\|Q_{1,t}({x}_{j,t})-x_{j,t}\|\Bigg\|\sum_{j=1}^N r_{ij}x_{j,t}-{\alpha} {y}_{i,t}-x_{t+1}^*\Bigg\|\notag\\
			&+\Bigg\|\sum_{j=1}^N r_{ij}(Q_{1,t}({x}_{j,t})-x_{j,t})\Bigg\|^2\Bigg),\label{2.17}
		\end{align}
		according to (\ref{2.17}) and Theorem \ref{theorem1}, we have
		\begin{align}
			&\sum_{i=1}^N \pi_i\|x_{i,t+1}-x_{t+1}^*\|^2\notag\\
			\leq& \sum_{i=1}^N \pi_i\|x_{i,t}-x_{t}^*\|^2-2\alpha\sum_{i=1}^N \pi_i\Bigg<\sum_{j=1}^N r_{ij}x_{j,t}-x_t^*,y_{i,t}\Bigg>\notag\\
			&+L_y^2\alpha^2+\sum_{i=1}^N \pi_i\Bigg(2\|x_{t+1}^*-x_t^*\|\Bigg\|\sum_{j=1}^N r_{ij}x_{j,t}-{\alpha} {y}_{i,t}-x_{t}^*\Bigg\|\notag\\
			&+2\Bigg\|\sum_{j=1}^N r_{ij}(Q_{1,t}({x}_{j,t})-x_{j,t})\Bigg\|\Bigg\|\sum_{j=1}^N r_{ij}x_{j,t}-{\alpha} {y}_{i,t}-x_{t+1}^*\Bigg\|+\|\sum_{j=1}^N r_{ij}(Q_{1,t}({x}_{j,t})-x_{j,t})\|^2\Bigg)\notag\\
			&+\|x_{t+1}^*-x_t^*\|^2\notag\\
			=&\sum_{i=1}^N \pi_i\|x_{i,t}-x_{t}^*\|^2+L_y^2\alpha^2-2\alpha\Bigg[\sum_{i=1}^N \pi_i\Bigg<\sum_{j=1}^N r_{ij}x_{j,t}-\overline{x}_t,y_{i,t}\Bigg>\notag\\
			&+\Bigg<\overline{x}_t-x_t^*,\sum_{i=1}^N \pi_iy_{i,t}-\pi^Tu\sum_{i=1}^N m_{i,t}\Bigg>+\pi^Tu\Bigg<\overline{x}_t-x_t^*,\sum_{i=1}^N (m_{i,t}-m_{i,t}')\Bigg>\notag\\
			&+\pi^Tu\Bigg<\overline{x}_t-x_t^*,\sum_{i=1}^N m_{i,t}'\Bigg>\Bigg]+\sum_{i=1}^N \pi_i\Bigg(2\|x_{t+1}^*-x_t^*\|\Bigg\|\sum_{j=1}^N r_{ij}x_{j,t}-{\alpha} {y}_{i,t}-x_{t}^*\Bigg\|\notag\\
			&+2\Bigg\|\sum_{j=1}^N r_{ij}(Q_{1,t}({x}_{j,t})-x_{j,t})\Bigg\|\Bigg\|\sum_{j=1}^N r_{ij}x_{j,t}-{\alpha} {y}_{i,t}-x_{t+1}^*\Bigg\|+\Bigg\|\sum_{j=1}^N r_{ij}(Q_{1,t}({x}_{j,t})-x_{j,t})\Bigg\|^2\Bigg)\notag\\
			&+\|x_{t+1}^*-x_t^*\|^2.\label{2.20}
		\end{align}
	    Recall that the two momentum variables satisfy
	    \begin{align*}
	    	m_{i,t}
	    	={}&
	    	\hat{\nabla}_2 f_{i,t}
	    	(x_{i,t},u_{i,t},\delta_t)+(1-\beta)
	    	\left[
	    	m_{i,t-1}
	    	-\hat{\nabla}_2 f_{i,t-1}
	    	(x_{i,t-1},u_{i,t-1},\delta_{t-1})
	    	\right],
	    \end{align*}
	    \begin{align*}
	    	m'_{i,t}
	    	={}&
	    	\hat{\nabla}_2 f_{i,t}
	    	(\bar{x}_t,u_{i,t},\delta_t)+(1-\beta)
	    	\left[
	    	m'_{i,t-1}
	    	-\hat{\nabla}_2 f_{i,t-1}
	    	(\bar{x}_{t-1},u_{i,t-1},\delta_{t-1})
	    	\right],
	    \end{align*}
	    and $m_{i,1}'=\hat{\nabla}_2 f_{i,1}(\overline{x}_{1})$. For simplicity, define $G_{i,t}(x)=\hat{\nabla}_2 f_{i,t}(x,u_{i,t},\delta_t)$, $\hat{e}_{i,t}=G_{i,t}(x_{i,t})-G_{i,t}(\bar{x}_t)$, and $d_{i,t}=m_{i,t}-m'_{i,t}$. Subtracting the above two recursive relations yields $d_{i,t}=\hat{e}_{i,t}+(1-\beta)(d_{i,t-1}-\hat{e}_{i,t-1})$. Let $r_{i,t}=d_{i,t}-\hat{e}_{i,t}$, then $r_{i,t}=(1-\beta)r_{i,t-1}$. Consequently, for any $t\geq 1$,
	    \begin{equation}
	    	d_{i,t}
	    	=
	    	\hat{e}_{i,t}+(1-\beta)^{t-1}r_{i,1},
	    	\label{eq:momentum_difference}
	    \end{equation}
	    where $r_{i,1}=m_{i,1}-m'_{i,1}-\hat{\nabla}_2 f_{i,1}(x_{i,1},u_{i,1},\delta_1)+\hat{\nabla}_2 f_{i,1}(\bar{x}_1,u_{i,1},\delta_1)$. 
	    It follows from \eqref{eq:momentum_difference} that
	    \begin{align}
	    	&\mathbb{E}\left[
	    	\left\langle
	    	\bar{x}_t-x_t^*,
	    	\sum_{i=1}^N(m_{i,t}-m'_{i,t})
	    	\right\rangle
	    	\right]
	    	\nonumber\\
	    	={}&
	    	\mathbb{E}\left[
	    	\left\langle
	    	\bar{x}_t-x_t^*,
	    	\sum_{i=1}^N \hat{e}_{i,t}
	    	\right\rangle
	    	\right]+(1-\beta)^{t-1}
	    	\mathbb{E}\left[
	    	\left\langle
	    	\bar{x}_t-x_t^*,
	    	\sum_{i=1}^N r_{i,1}
	    	\right\rangle
	    	\right].
	    	\label{eq:inner_product_decomposition}
	    \end{align}
	    By the definition of the two-point gradient estimator, we have
	    \begin{align*}
	    	&G_{i,t}(x_{i,t})-G_{i,t}(\bar{x}_t)
	    	\nonumber\\
	    	={}&
	    	\frac{d}{2\delta_t}
	    	\big[
	    	f_{i,t}(x_{i,t}+\delta_t u_{i,t})
	    	-f_{i,t}(x_{i,t}-\delta_t u_{i,t})-f_{i,t}(\bar{x}_t+\delta_t u_{i,t})
	    	+f_{i,t}(\bar{x}_t-\delta_t u_{i,t})
	    	\big]u_{i,t}.
	    \end{align*}
	    From Assumption \ref{B2} and $\|u_{i,t}\|=1$, we have
	    \begin{align*}
	    	\|G_{i,t}(x_{i,t})-G_{i,t}(\bar{x}_t)\| \leq
	    	2mM\|x_{i,t}-\bar{x}_t\|.
	    \end{align*}
	    Therefore, using the Cauchy-Schwarz inequality, we have
	    \begin{align}\label{3.9}
	    	&\mathbb{E}\left[
	    	\left\langle
	    	\bar{x}_t-x_t^*,
	    	\sum_{i=1}^N \hat{e}_{i,t}
	    	\right\rangle
	    	\right]\leq
	    	\mathbb{E}\left[
	    	\|\bar{x}_t-x_t^*\|
	    	\sum_{i=1}^N\|\hat{e}_{i,t}\|
	    	\right]\leq
	    	2mM\sum_{i=1}^N
	    	\mathbb{E}\left[
	    	\|\bar{x}_t-x_t^*\|
	    	\|x_{i,t}-\bar{x}_t\|
	    	\right].
	    \end{align}
	    From \eqref{3.9} and Assumption \ref{B1}, we have
	    \begin{align}
	    	&\mathbb{E}\left[
	    	\left\langle
	    	\bar{x}_t-x_t^*,
	    	\sum_{i=1}^N \hat{e}_{i,t}
	    	\right\rangle
	    	\right]\leq
	    	4DmM\sum_{i=1}^N
	    	\mathbb{E}\left[
	    	\|x_{i,t}-\bar{x}_t\|
	    	\right].
	    	\label{eq:first_term_bound}
	    \end{align}
	    For the second term in
	    \eqref{eq:inner_product_decomposition}, from Assumption \ref{B1}, we obtain
	    \begin{align}
	    	&\mathbb{E}\left[
	    	\left\langle
	    	\bar{x}_t-x_t^*,
	    	\sum_{i=1}^N r_{i,1}
	    	\right\rangle
	    	\right]\leq
	    	2D\mathbb{E}\left[
	    	\left\|\sum_{i=1}^N r_{i,1}\right\|
	    	\right].
	    	\label{eq:second_term_bound}
	    \end{align}
	    Combining
	    \eqref{eq:inner_product_decomposition},
	    \eqref{eq:first_term_bound}, and
	    \eqref{eq:second_term_bound}, we finally obtain
	    \begin{align}
	    	\mathbb{E}\left[
	    	\left\langle
	    	\bar{x}_t-x_t^*,
	    	\sum_{i=1}^N(m_{i,t}-m'_{i,t})
	    	\right\rangle
	    	\right]\leq
	    	4DmM\sum_{i=1}^N
	    	\mathbb{E}\left[
	    	\|x_{i,t}-\bar{x}_t\|
	    	\right]+
	    	2D(1-\beta)^{t-1}
	    	\mathbb{E}\left[
	    	\left\|\sum_{i=1}^N r_{i,1}\right\|
	    	\right].
	    	\label{eq:final_momentum_difference_bound}
	    \end{align}
	    Let $\{\mathcal F_t\}_{t\geq 0}$ be the filtration
	    generated by all random variables up to time $t$.
	    Since $x_{i,t}$ and $\bar{x}_t$ are determined
	    before the random direction $u_{i,t}$ is sampled,
	    they are $\mathcal F_{t-1}$-measurable.
	    Moreover, $u_{i,t}$ is independent of
	    $\mathcal F_{t-1}$. Therefore, by Lemma \ref{lemma:two-point}, we have $$\mathbb E\left[
	    	\hat{\nabla}_2 f_{i,t}
	    	(x_{i,t},u_{i,t},\delta_t)
	    	\mid\mathcal F_{t-1}
	    	\right]
	    	=\nabla\hat f_{i,t}(x_{i,t}),$$ and $$\mathbb E\left[
	    	\hat{\nabla}_2 f_{i,t}
	    	(\bar{x}_t,u_{i,t},\delta_t)
	    	\mid\mathcal F_{t-1}
	    	\right]
	    	=\nabla\hat f_{i,t}(\bar{x}_t).$$
	    Moreover, $x_t^*$ is deterministic. Hence, $\bar{x}_t-x_t^*$ is also $\mathcal{F}_{t-1}$-measurable. Taking expectations on both sides of  (\ref{algorithm3}), and from Lemma \ref{lemma:two-point}, we have 
		\begin{align}
			\mathbb{E}(m_{i,t})=\mathbb{E}(\nabla \hat{f}_{i,t}(x_{i,t}))+(1-\beta)(\mathbb{E}(m_{i,t-1})-\mathbb{E}(\nabla \hat{f}_{i,t-1}(x_{i,t-1}))).\label{2.41}
		\end{align}
		From (\ref{2.41}), we have 
		\begin{align*}
			\|\mathbb{E}(m_{i,t})-\mathbb{E}(\nabla \hat{f}_{i,t}(x_{i,t}))\|=(1-\beta)^{t-1}\|\mathbb{E}(m_{i,1})-\mathbb{E}(\nabla \hat{f}_{i,1}(x_{i,1}))\|.
		\end{align*}
	    Similarly, from $m_{i,1}'=\hat{\nabla}_2 f_{i,1}(\overline{x}_{1})$, we have 
	    \begin{align}
	    	\|\mathbb{E}(m_{i,t}')-\mathbb{E}(\nabla \hat{f}_{i,t}(\overline{x}_t))\|=(1-\beta)^{t-1}\|\mathbb{E}(m_{i,1}')-\mathbb{E}(\nabla \hat{f}_{i,1}(\overline{x}_{1}))\|=0.\label{2.43}
	    \end{align}
		Taking expectations on both sides of (\ref{2.20}), from Assumptions \ref{B1}, \ref{AS1}, and \ref{AS2}, (\ref{2.43}), and  (\ref{quantizer}), we have
		\begin{align}
			&\pi^Tu\mathbb{E}\left[
			\hat{f}_{t}(\bar{x}_t)-\hat{f}_{t}(x_t^*)
			\right]
			\nonumber\\
			\leq{}&
			\frac{1}{2\alpha}\sum_{i=1}^N\pi_i
			\left(
			\mathbb{E}\|x_{i,t}-x_t^*\|^2
			-\mathbb{E}\|x_{i,t+1}-x_{t+1}^*\|^2
			\right)
			\nonumber\\
			&+\frac{1}{2\alpha}
			\Bigg[
			(4D+2\alpha L_y)\|x_{t+1}^*-x_t^*\|
			+\frac{41mC_1}{54t}(2D+\alpha L_y)+\frac{13mC_1^2}{72t^2}
			\Bigg]
			+\frac{D}{\alpha}\|x_{t+1}^*-x_t^*\|\notag\\
			&+L_y\mathbb{E}\|Rx_t-\hat{x}_t\|+\left(
			2D\pi^TuNL
			+4DmM\pi^Tu\sqrt{N}
			\right)
			\mathbb{E}\|x_t-\hat{x}_t\|+\frac{L_y^2\alpha}{2}
			\nonumber\\
			&+\mathbb{E}\left[
			\left\langle
			\bar{x}_t-x_t^*,
			\pi^Tu\sum_{i=1}^N m_{i,t}
			-\sum_{i=1}^N\pi_i y_{i,t}
			\right\rangle
			\right]
			\nonumber\\
			&+2D\pi^Tu(1-\beta)^{t-1}
			\sum_{i=1}^N
			\mathbb{E}\left[
			\left\|m_{i,1}
			-\hat{\nabla}_2 f_{i,1}
			(x_{i,1},u_{i,1},\delta_1)
			\right\|
			\right].
			\label{2.11}
		\end{align}
		From the algorithm (\ref{compact2}), we know that
		\begin{eqnarray}
			x_{t+1}&=&Rx_t+Re_t+\epsilon_t\notag\\
			&=&R^tx_1+\sum_{l=1}^t R^{l-1}(Re_{t+1-l}+\epsilon_{t+1-l}).\label{2.1}
		\end{eqnarray}
		Left multiplying $\hat{\pi}$ on the both sides of (\ref{2.1}), where $\hat{\pi}=(\textbf{1}\pi^T)\otimes I$, we have
		\begin{eqnarray}
			\hat{x}_{t+1}=\hat{\pi} x_1+\sum_{l=1}^t \hat{\pi}(e_{t+1-l}+\epsilon_{t+1-l}).\label{2.2}
		\end{eqnarray}
		From (\ref{2.1}), (\ref{2.2}), Assumption \ref{B1}, and Lemma \ref{lemma1}, we have
		\begin{align}
			&\|x_{t+1}-\hat{x}_{t+1}\|\notag\\
			\leq& \|R^t-\hat{\pi}\|\|x_1\|+\sum_{l=1}^t \Bigg(\|R^{l-1}-\hat{\pi}\|\|\epsilon_{t+1-l}\|+\|R^{l}-\hat{\pi}\|\|e_{t+1-l}\|\Bigg)\notag\\
			\leq& \Lambda D\gamma^t+\Lambda \sum_{l=1}^t \gamma^{l-1}(\|\epsilon_{t+1-l}\|+\gamma\|e_{t+1-l}\|).\label{2.3}
		\end{align}
		Taking expectations on both sides of (\ref{2.3}), and from (\ref{quantizer}), we have
		\begin{align}
			\mathbb{E}(\|x_{t+1}-\hat{x}_{t+1}\|)\leq& \Lambda D\gamma^t+\Lambda \sum_{l=1}^t \Bigg(\gamma^{l-1}\mathbb{E}(\|\epsilon_{t+1-l}\|)+\gamma^l\frac{41NC_1m}{108(t+1-l)^2}\Bigg).\label{2.23}
		\end{align}
		From (\ref{2.1}) and Lemma \ref{lemma1}, we have
		\begin{align}
			\mathbb{E}(\|x_t-x_{t-1}\|)\leq& 2\Lambda \Bigg[D\gamma^{t-2}+\sum_{l=2}^{t-1}\gamma^{l-2}\Bigg(\mathbb{E}(\|\epsilon_{t-l}\|)+\frac{41NC_1m}{108(t-l)^2}\Bigg)\Bigg].\label{2.22}
		\end{align}
		From (\ref{compact1}), we have $\hat{u}[y_t-m_t]=(u\otimes I)(\textbf{1}\otimes I)\sum_{l=1}^{t}q_{l},$ where $q_l=Q'_{2,l}(y_{l})-y_l$. Hence,
		\begin{align}
			\hat{u}m_t-y_t=&\hat{u}y_t-(u\otimes I)(\textbf{1}\otimes I)\sum_{l=1}^{t}q_{l}-y_t.\label{2.5}
		\end{align}
		Obviously, we have
		\begin{eqnarray}
			\hat{u}y_t=\hat{u}y_1+\sum_{l=2}^t \hat{u}s_l.\label{2.6}
		\end{eqnarray}
		 Left Multiplying $\hat{\pi}^T$ on both sides of (\ref{2.5}), and from (\ref{2.6}), we have
		\begin{align}
			&\hat{\pi}^T\hat{u}m_t-\hat{\pi}^Ty_t\notag\\
			=& -\hat{\pi}^T\sum_{l=2}^t (C^{t-l}-\hat{u})s_l-\hat{\pi}^T(C^{t-1}-\hat{u})y_1-\hat{\pi}^T(u \otimes I)(\textbf{1}\otimes I)\sum_{l=1}^{t}q_{l}.\label{2.7}
		\end{align}
	    For the term involving $s_l$, recall that
	    $s_l=\hat{\nabla}_2 f_{l}(x_{l})-\hat{\nabla}_2 f_{l-1}(x_{l-1})+C(Q'_{2,l-1}(y_{l-1})-y_{l-1})+((1-\beta)^{l-1}-(1-\beta)^{l-2})(m_1-\hat{\nabla}_2f_{1}(x_{1}))$,
	    where $q_{l-1}=Q'_{2,l-1}(y_{l-1})-y_{l-1}.$ Let $B_{t,l}=\hat{\pi}^T(C^{t-l}-\hat{u}).$ By Lemma \ref{lemma1}, we have $\|B_{t,l}\|\leq \|\hat{\pi}^T\|\Lambda\gamma^{t-l}.$ Since
	    $\overline{x}_{l-1}-x_{l-1}^*$ is measurable with respect to
	    $\mathcal F_{l-2}$, $\mathbb E\left[
	    	\hat{\nabla}_2 f_{i,l}
	    	(x_{i,l},u_{i,l},\delta_l)
	    	\mid\mathcal F_{l-1}
	    	\right]
	    	=\mu_{i,l}$, and $\mathbb E\left[
	    	\hat{\nabla}_2 f_{i,l-1}
	    	(x_{i,l-1},u_{i,l-1},\delta_{l-1})
	    	\mid\mathcal F_{l-2}
	    	\right]
	    	=\mu_{i,l-1},$
	    where $\mu_{i,l}=\nabla\hat f_{i,l}(x_{i,l}).$ From Lemma \ref{lemma:two-point}, we obtain
	    \begin{align}\label{3.3}
	    	&\mathbb E\left[
	    	\left\langle
	    	\bar{x}_t-x_t^*,
	    	B_{t,l}
	    	\left(
	    	\hat{\nabla}_2 f_{l}(x_{l})
	    	-\hat{\nabla}_2 f_{l-1}(x_{l-1})
	    	\right)
	    	\right\rangle
	    	\right]\notag\\
	    	={}&
	    	\mathbb E\left[
	    	\left\langle
	    	\bar{x}_{l-1}-x_{l-1}^*,
	    	B_{t,l}(\mu_l-\mu_{l-1})
	    	\right\rangle
	    	\right]\notag\\
	    	&+
	    	\mathbb E\left[
	    	\left\langle
	    	(\bar{x}_t-x_t^*)-(\bar{x}_{l-1}-x_{l-1}^*),
	    	B_{t,l}
	    	\left(
	    	\hat{\nabla}_2 f_{l}(x_{l})
	    	-\hat{\nabla}_2 f_{l-1}(x_{l-1})
	    	\right)
	    	\right\rangle
	    	\right],
	    \end{align}
	    where $\mu_l=col(\mu_{1,l},\ldots,\mu_{N,l}).$ Furthermore, by Lemma \ref{lemma:two-point}, we have
	    \begin{align}\label{3.4}
	    	\|\mu_l-\mu_{l-1}\|
	    	\leq{}&
	    	v_l+L\|x_l-x_{l-1}\|+\sqrt{N}L(\delta_l+\delta_{l-1}),
	    \end{align}
	    where $v_l=
	    \left(
	    \sum_{i=1}^N
	    \left[
	    \sup_{x\in\mathcal X}
	    \|\nabla f_{i,l}(x)-\nabla f_{i,l-1}(x)\|
	    \right]^2
	    \right)^{1/2}$. By Assumption \ref{B1}, Lemma \ref{lemma:two-point}, \eqref{3.3}, and \eqref{3.4}, we have
	    \begin{align}\label{3.6}
	    	&\left|
	    	\mathbb E\left[
	    	\left\langle
	    	\bar{x}_t-x_t^*,
	    	B_{t,l}
	    	\left(
	    	\hat{\nabla}_2 f_{l}(x_{l})
	    	-\hat{\nabla}_2 f_{l-1}(x_{l-1})
	    	\right)
	    	\right\rangle
	    	\right]
	    	\right|\notag\\
	    	\leq{}&
	    	\|B_{t,l}\|
	    	\Bigg[
	    	2D\Big(
	    	v_l+L\mathbb E\|x_l-x_{l-1}\|+\sqrt{N}L(\delta_l+\delta_{l-1})
	    	\Big)\notag\\
	    	&+2mM\sqrt{N}\mathbb E\left\|(\bar{x}_t-x_t^*)-(\bar{x}_{l-1}-x_{l-1}^*)\right\|
	    	\Bigg].
	    \end{align}
	    For the quantization error term, by Assumption \ref{B1}, we have
	    \begin{align}\label{3.5}
	    	&\left|
	    	\mathbb E\left[
	    	\left\langle
	    	\bar{x}_t-x_t^*,
	    	B_{t,l}Cq_{l-1}
	    	\right\rangle
	    	\right]
	    	\right|\leq{}
	    	2D\|B_{t,l}\|\|C\|
	    	\mathbb E\|q_{l-1}\|.
	    \end{align}
	    Combining (\ref{3.6}) and (\ref{3.5}) yields
	    \begin{align}\label{3.1}
	    	&\left|\mathbb E\left[
	    	\left\langle
	    	\bar{x}_t-x_t^*,
	    	\hat{\pi}^T
	    	\sum_{l=2}^t(C^{t-l}-\hat{u})s_l
	    	\right\rangle\right]\right|\notag\\
	    	\leq{}&
	    	\|\hat{\pi}^T\|\Lambda
	    	\sum_{l=2}^t\gamma^{t-l}
	    	\Bigg(
	    	2D\Big[
	    	v_l+L\mathbb E\|x_l-x_{l-1}\|+\sqrt{N}L(\delta_l+\delta_{l-1})
	    	+\|C\|\mathbb E(\|q_{l-1}\|)
	    	\Big]\notag\\
	    	&+2mM\sqrt{N}\,
	    	\mathbb E\left\|
	    	(\bar{x}_t-x_t^*)-(\bar{x}_{l-1}-x_{l-1}^*)
	    	\right\|\notag\\
	    	&+2D((1-\beta)^{l-2}-(1-\beta)^{l-1})\mathbb{E}(\|m_1-\hat{\nabla}_2f_{1}(x_{1})\|)
	    	\Bigg).
	    \end{align}
	    From (\ref{2.7}), (\ref{3.1}), and Assumptions \ref{B1} and \ref{AS1}, we have
		\begin{align}
			&\Bigg|\mathbb{E}\Bigg[\Bigg<\overline{x}_t-x_t^*,\pi^Tu\sum_{i=1}^N m_{i,t}-\sum_{i=1}^N \pi_iy_{i,t}\Bigg>\Bigg]\Bigg|\notag\\
			\leq& 2D\|\hat\pi\|\|y_1\|\|C^{t-1}-\hat{u}\|+2D\|\hat\pi\|\|\hat{u}\|\sum_{l=1}^{t}\mathbb{E}(\|q_{l}\|)+\|\hat{\pi}^T\|\Lambda
			\sum_{l=2}^t\gamma^{t-l}
			\Bigg(
			2D\Big[
			v_l+L\mathbb E\|x_l-x_{l-1}\|\notag\\
			&+\sqrt{N}L(\delta_l+\delta_{l-1})
			+\|C\|\mathbb E(\|q_{l-1}\|)
			\Big]+2mM\sqrt{N}\,
			\mathbb E\left\|
			(\bar{x}_t-x_t^*)-(\bar{x}_{l-1}-x_{l-1}^*)
			\right\|\notag\\
			&+2D((1-\beta)^{l-2}-(1-\beta)^{l-1})\mathbb{E}(\|m_1-\hat{\nabla}_2f_{1}(x_{1})\|)
			\Bigg).\label{2.24}
		\end{align}
		Let $z_t=\bar{x}_t-x_t^*$. By the triangle inequality, for any $2\leq l\leq t\leq T$,
		\begin{align*}
			\|z_t-z_{l-1}\|=\left\|\sum_{k=l}^{t}(z_k-z_{k-1})\right\|\leq \sum_{k=l}^{t}\|z_k-z_{k-1}\|.
		\end{align*}
		Consequently,
		\begin{align}
			&\sum_{t=2}^T\sum_{l=2}^t
			\gamma^{t-l}\mathbb{E}\|z_t-z_{l-1}\|
			\nonumber\\
			\leq&
			\sum_{t=2}^T\sum_{l=2}^t
			\gamma^{t-l}
			\sum_{k=l}^{t}
			\mathbb{E}\|z_k-z_{k-1}\|
			\nonumber\\
			=&
			\sum_{t=2}^T\sum_{k=2}^{t}
			\left(
			\sum_{l=2}^{k}\gamma^{t-l}
			\right)
			\mathbb{E}\|z_k-z_{k-1}\|
			\nonumber\\
			=&
			\sum_{k=2}^T
			\left(
			\sum_{t=k}^{T}\sum_{l=2}^{k}
			\gamma^{t-l}
			\right)
			\mathbb{E}\|z_k-z_{k-1}\|
			\nonumber\\
			=&
			\sum_{k=2}^T
			\left(
			\sum_{t=k}^{T}\gamma^{t-k}
			\right)
			\left(
			\sum_{l=2}^{k}\gamma^{k-l}
			\right)
			\mathbb{E}\|z_k-z_{k-1}\|
			\nonumber\\
			=&
			\sum_{k=2}^T
			\frac{1-\gamma^{T-k+1}}{1-\gamma}
			\frac{1-\gamma^{k-1}}{1-\gamma}
			\mathbb{E}\|z_k-z_{k-1}\|
			\nonumber\\
			\leq&
			\frac{1}{(1-\gamma)^2}
			\sum_{k=2}^T
			\mathbb{E}\|z_k-z_{k-1}\|.
			\label{eq:double_sum_bound}
		\end{align}
		Since $z_k=\bar{x}_k-x_k^*$, we have
		\begin{align}\label{3.7}
			\|z_k-z_{k-1}\|
			&\leq
			\|\bar{x}_k-\bar{x}_{k-1}\|
			+\|x_k^*-x_{k-1}^*\|.
		\end{align}
		Summing both sides of \eqref{3.7} over $k=2,\ldots,T$, and
		taking expectations, we obtain
		\begin{align}\label{3.8}
			&\sum_{k=2}^T
			\mathbb{E}\|z_k-z_{k-1}\|\leq
			\sum_{k=2}^T
			\mathbb{E}\|\bar{x}_k-\bar{x}_{k-1}\|
			+P_T.
		\end{align}
		Combining \eqref{3.8} with
		\eqref{eq:double_sum_bound}, we obtain
		\begin{align}
			&\sum_{t=2}^T\sum_{l=2}^t
			\gamma^{t-l}\mathbb{E}\|z_t-z_{l-1}\|\leq
			\frac{1}{(1-\gamma)^2}
			\left(
			\sum_{k=2}^T
			\mathbb{E}\|\bar{x}_k-\bar{x}_{k-1}\|
			+P_T
			\right).
		\end{align}
		Summing both sides of (\ref{2.24}) over $t=1$ to $T$, and taking expectations, and then applying Lemma \ref{lemma1} and (\ref{2.22}), we have
		\begin{align}
			&\sum_{t=1}^T \mathbb{E}\Bigg[\Bigg<\overline{x}_t-x_t^*,\pi^Tu\sum_{i=1}^N m_{i,t}-\sum_{i=1}^N \pi_iy_{i,t}\Bigg>\Bigg]\notag\\
			\leq& 2D\Lambda \|\hat\pi\| \|y_1\|/(1-\gamma)+2D\|\hat\pi\|\|\hat{u}\|\frac{41NC_2Tm}{54}+\Lambda\|\hat\pi\|\Bigg(2D\sum_{t=2}^T v_t+(2\Lambda(2DL+2mM\sqrt{N})\notag\\
			&+2mM\sqrt{N}/(1-\gamma))\Bigg(\frac{D}{1-\gamma}+\frac{\mathbb{E}(\sum_{t=1}^T \|\epsilon_t\|)}{1-\gamma}+\frac{41NC_1m}{54(1-\gamma)}\Bigg)+4D\sqrt{N}L\sum_{t=1}^T \delta_t\notag\\
			&+2D\|C\|\frac{41NC_2Tm}{54}\Bigg)/(1-\gamma)+2m\|\hat\pi\|\Lambda\sqrt{N}MP_T/(1-\gamma)^2\notag\\
			&+2D\Lambda \|\hat\pi\|\mathbb{E}(\|m_1-\hat{\nabla}_2f_{1}(x_{1})\|)/(1-\gamma).\label{2.21}
		\end{align}
	   	Summing both sides of (\ref{2.11}) over $t=1$ to $T$, and from (\ref{2.23}), (\ref{2.21}), $C_2\leq \frac{1}{\sqrt{T}}$, and $\alpha=C_3/\sqrt{T}$, we have
		\begin{align}
			&\sum_{t=1}^T \mathbb{E}\Bigg[\hat{f}_t(\bar{x}_t)-\hat{f}_t(x_t^*)\Bigg]\notag\\
			\leq&\frac{1}{\pi^Tu}\Bigg[\frac{\sum_{i=1}^N \|x_{i,1}-x_1^*\|^2\sqrt{T}}{2C_3}+\frac{3DP_T\sqrt{T}}{C_3}+L_yP_T+\frac{41mC_1D\sqrt{T}(1+\ln{T})}{54C_3}\notag\\
			&+\frac{41mC_1L_y(1+\ln{T})}{108}+\frac{13mC_1^2\sqrt{T}}{72C_3}+(L_y\|R\|+2D\pi^TuNL+4DmM\pi^Tu\sqrt{N})\Bigg[\frac{\Lambda D}{1-\gamma}\notag\\
			&+\frac{\Lambda }{1-\gamma}\sum_{t=1}^T \mathbb{E}[\|\epsilon_t\|]+\frac{41N\Lambda C_1m}{54(1-\gamma)}\Bigg]\notag\\
			&+2D\Lambda \|\hat\pi\| \|y_1\|/(1-\gamma)+2D\|\hat\pi\|\|\hat{u}\|\frac{41NC_2Tm}{54}+\Lambda\|\hat\pi\|\Bigg(2D\sum_{t=2}^T v_t+(2\Lambda(2DL\notag\\
			&+2mM\sqrt{N})+2mM\sqrt{N}/(1-\gamma))\Bigg(\frac{D}{1-\gamma}+\frac{\mathbb{E}(\sum_{t=1}^T \|\epsilon_t\|)}{1-\gamma}+\frac{41NC_1m}{54(1-\gamma)}\Bigg)+4D\sqrt{N}L\sum_{t=1}^T \delta_t\notag\\
			&+2D\|C\|\frac{41NC_2Tm}{54}\Bigg)/(1-\gamma)+2m\|\hat\pi\|\Lambda\sqrt{N}MP_T/(1-\gamma)^2+C_3L_y^2\sqrt{T}\notag\\
			&+2D\Lambda \|\hat\pi\|\mathbb{E}(\|m_1-\hat{\nabla}_2f_{1}(x_{1})\|)/(1-\gamma)\Bigg]+\frac{2ND}{\beta}
			\sum_{i=1}^N
			\mathbb{E}\left[
			\left\|
			m_{i,1}
			-\hat{\nabla}_2 f_{i,1}
			(x_{i,1},u_{i,1},\delta_1)
			\right\|
			\right].\label{2.14}
		\end{align}
		From the property of $\mathcal{P}_\mathcal{X}$ and Theorem \ref{theorem1}, we have
		\begin{align}
			\mathbb{E}[\|\epsilon_t\|]\leq& \mathbb{E}[\|\mathcal{P}_\mathcal{X}\{RQ'_{1,t}(x_t)-\alpha y_t\}-Rx_t\|]+\mathbb{E}[\|RQ'_{1,t}(x_t)-Rx_t\|]\notag\\
			\leq& \mathbb{E}[\|RQ'_{1,t}(x_t)-\alpha y_t-Rx_t\|]+\mathbb{E}[\|RQ'_{1,t}(x_t)-Rx_t\|]\notag\\
			\leq& 2\mathbb{E}[\|RQ'_{1,t}(x_t)-Rx_t\|]+\alpha L_y\notag\\
			\leq& \frac{41m\|R\|C_1}{54t}+\alpha L_y,\label{2.15}
		\end{align}
		from Lemma \ref{lemma:two-point}, Assumptions \ref{B2} and \ref{B1}, (\ref{2.23}), (\ref{2.14}), (\ref{2.15}), and the algorithm (\ref{algorithm2}), we have
		\begin{align*}
			&\mathbb{E}(R_T^D)\notag\\
			=& \sum_{t=1}^T\sum_{i=1}^N \mathbb{E}\Bigg[f_t(x_{i,t})-f_t(\bar{x}_t)\Bigg]+N\sum_{t=1}^T \mathbb{E}\Bigg[f_t(\bar{x}_t)-f_t(x_t^*)\Bigg]\notag\\
			\leq& MN\sum_{t=1}^T \mathbb{E}(\|x_{t}-\hat{x}_t\|)+\frac{N}{\pi^Tu}\Bigg[\frac{\sum_{i=1}^N \|x_{i,1}-x_1^*\|^2\sqrt{T}}{2C_3}+L_yP_T+\frac{41mC_1D\sqrt{T}(1+\ln{T})}{54C_3}\notag\\
			&+\frac{41mC_1L_y(1+\ln{T})}{108}+\frac{13mC_1^2\sqrt{T}}{72C_3}+(L_y\|R\|+2D\pi^TuNL+4DmM\pi^Tu\sqrt{N})\notag\\
			&\times\Bigg[\frac{\Lambda D}{1-\gamma}+\frac{\Lambda }{1-\gamma}\sum_{t=1}^T \mathbb{E}[\|\epsilon_t\|]+\frac{41N\Lambda C_1m}{54(1-\gamma)}\Bigg]+C_3L_y^2\sqrt{T}\notag\\
			&+2D\Lambda \|\hat\pi\| \|y_1\|/(1-\gamma)+2D\|\hat\pi\|\|\hat{u}\|\frac{41N\sqrt{T}m}{54}+\Lambda\|\hat\pi\|\Bigg(2D\sum_{t=2}^T v_t+(2\Lambda(2DL\notag\\
			&+2mM\sqrt{N})+2mM\sqrt{N}/(1-\gamma))\Bigg(\frac{D}{1-\gamma}+\frac{\mathbb{E}(\sum_{t=1}^T \|\epsilon_t\|)}{1-\gamma}+\frac{41NC_1m}{54(1-\gamma)}\Bigg)+4D\sqrt{N}L\sum_{t=1}^T \delta_t\notag\\
			&+2D\|C\|\frac{41N\sqrt{T}m}{54}\Bigg)/(1-\gamma)+2m\sqrt{N}M\|\hat\pi\|\Lambda P_T/(1-\gamma)^2+\frac{3DP_T\sqrt{T}}{C_3}\notag\\
			&+2D\Lambda \|\hat\pi\|\mathbb{E}(\|m_1-\hat{\nabla}_2f_{1}(x_{1})\|)/(1-\gamma)\Bigg]+2LN\sum_{t=1}^T \delta_t\notag\\
			&+\frac{2ND}{\beta}
			\sum_{i=1}^N
			\mathbb{E}\left[
			\left\|
			m_{i,1}
			-\hat{\nabla}_2 f_{i,1}
			(x_{i,1},u_{i,1},\delta_1)
			\right\|
			\right]\notag\\
			\leq& MN\Bigg(\frac{\Lambda D}{1-\gamma}+\frac{\Lambda}{1-\gamma}\Bigg(\frac{41m\|R\|C_1(1+\ln{T})}{54}+C_3L_y\sqrt{T}\Bigg)+\frac{41N\Lambda C_1m}{54(1-\gamma)}\Bigg)\notag\\
			&+\frac{N}{\pi^Tu}\Bigg[\frac{\sum_{i=1}^N \|x_{i,1}-x_1^*\|^2\sqrt{T}}{2C_3}+L_yP_T+\frac{41mC_1D\sqrt{T}(1+\ln{T})}{54C_3}+\frac{41mC_1L_y(1+\ln{T})}{108}\notag\\
			&+\frac{13mC_1^2\sqrt{T}}{72C_3}+(L_y\|R\|+2D\pi^TuNL+4DmM\pi^Tu\sqrt{N})\Bigg[\frac{\Lambda D}{1-\gamma}\notag\\
			&+\frac{\Lambda}{1-\gamma}\Bigg(\frac{41m\|R\|C_1(1+\ln{T})}{54}+C_3L_y\sqrt{T}\Bigg)+\frac{41N\Lambda C_1m}{54(1-\gamma)}\Bigg]+C_3L_y^2\sqrt{T}\notag\\
			&+2D\Lambda \|\hat\pi\| \|y_1\|/(1-\gamma)+2D\|\hat\pi\|\|\hat{u}\|\frac{41N\sqrt{T}m}{54}\notag\\
			&+\Lambda\|\hat\pi\|\Bigg(2DV_T+(2\Lambda(2DL+2mM\sqrt{N})+2mM\sqrt{N}/(1-\gamma))\Bigg(\frac{D}{1-\gamma}\notag\\
			&+\frac{41m\|R\|C_1(1+\ln{T})+54C_3L_y\sqrt{T}}{54(1-\gamma)}+\frac{41NC_1m}{54(1-\gamma)}\Bigg)+4D\sqrt{N}L\sum_{t=1}^T \delta_t\notag\\
			&+2D\|C\|\frac{41N\sqrt{T}m}{54}\Bigg)/(1-\gamma)+2m\sqrt{N}M\|\hat\pi\|\Lambda P_T/(1-\gamma)^2+\frac{3DP_T\sqrt{T}}{C_3}\notag\\
			&+2D\Lambda \|\hat\pi\|\mathbb{E}(\|m_1-\hat{\nabla}_2f_{1}(x_{1})\|)/(1-\gamma)\Bigg]+2LN\sum_{t=1}^T \delta_t\notag\\
			&+\frac{2ND}{\beta}
			\sum_{i=1}^N
			\mathbb{E}\left[
			\left\|
			m_{i,1}
			-\hat{\nabla}_2 f_{i,1}
			(x_{i,1},u_{i,1},\delta_1)
			\right\|
			\right].
		\end{align*}
		The proof is complete.
	\end{IEEEproof}
    \begin{remark}
    	The upper bound given in Theorem \ref{theorem3} is of order $O(\sqrt{T}+P_T+V_T)$, where $P_T$ and $V_T$
    		measure the cumulative variation of the online optimization problem.
    		When $P_T=o(T)$, $V_T=o(T)$, and $\sum_{t=1}^T \delta_t=o(T)$, the expected dynamic regret
    		is sublinear.
    \end{remark}
	
	\section{Numerical simulation}
	Motivated by \cite{30}, we consider the following distributed 
	network parameter estimation problem:
	\begin{equation}
		\min_{x\in \mathcal{X}} \sum_{i=1}^{50} 
		\frac{1}{2}\|A_{i}x-q_{i,t}\|^2, \quad t=1,2,\dots,T,
	\end{equation}
	where $\mathcal{X}=\{x\in \mathbb{R}^5 \mid \|x\|\leq 0.7\}$. 
	Consider a communication network with 50 nodes. We use the same communication network as in \cite{72}. Every node 
	$i\in \{1,\dots,50\}$ receives $q_{i,t}$ at time step $t$. 
	We assume that none of the nodes has access to the true 
	parameter vector $s$. Let $q_{i,t}=s+b_{i,t}$, where 
	$s=0.02\mathbf{1}$ and each component of $b_{i,t}$ is 
	generated as $0.01u/t+0.002v$, where $u$ and $v$ are independently 
	chosen from the standard uniform distribution. Let 
	$A_i=B_i^TB_i+0.5I$, $i\in \{1,\dots,50\}$, where each entry 
	of $B_i\in\mathbb{R}^{5\times5}$ is independently drawn from 
	the standard normal distribution. The communication network 
	is characterized by matrices $R$ and $C$, where $C=R^T$ and 
	$R=[r_{ij}]_{50\times50}$ with
	\begin{equation}
		r_{ij}=
		\begin{cases}
			\displaystyle\frac{1+\operatorname{mod}(i,3)}
			{4+\operatorname{mod}(i,3)}, & j=i,\\[6pt]
			\displaystyle\frac{1}{4+\operatorname{mod}(i,3)}, 
			& \operatorname{mod}(j-i,50)\in\{1,7,19\},\\[6pt]
			0, & \text{otherwise}.
		\end{cases}
	\end{equation}
	
	We evaluate the performance of the proposed algorithm (\ref{algorithm1})-(\ref{algorithm3}). Among the two categories of online algorithms for unbalanced graphs (push-sum and push-pull), we take the online zeroth-order push-sum algorithm with limited communication data rate as the benchmark. In Figure 1, the step size of the proposed algorithm is set to $0.0001$, while that of the online zeroth-order push-sum algorithm with limited communication data rate is set to $\frac{1}{at}$, where $a$ is the minimum eigenvalue of $\sum_{i=1}^{50} A_i^TA_i$. Figure 1 shows the comparison between the proposed algorithm and the online zeroth-order push-sum algorithm with limited communication data rate. Meanwhile, we set the parameters of the two quantizers to be the same. We observe that the proposed algorithm outperforms the online zeroth-order push-sum algorithm with limited communication data rate, and the dynamic regrets of both algorithms are sublinear. Figure 2 shows the comparison of the proposed algorithm with limited communication data rate and ideal communication. Figures 3 and 4 show that the proposed algorithm achieves better performance when the quantization levels of $Q'_{1,t}$ and $Q'_{2,t}$ are large, respectively. Figure 5 compares the proposed algorithm under zeroth-order and first-order optimization. The performance under zeroth-order optimization is slightly worse than that under first-order optimization.
	\begin{figure}[h]
		\centering	
		\includegraphics[scale=0.63]{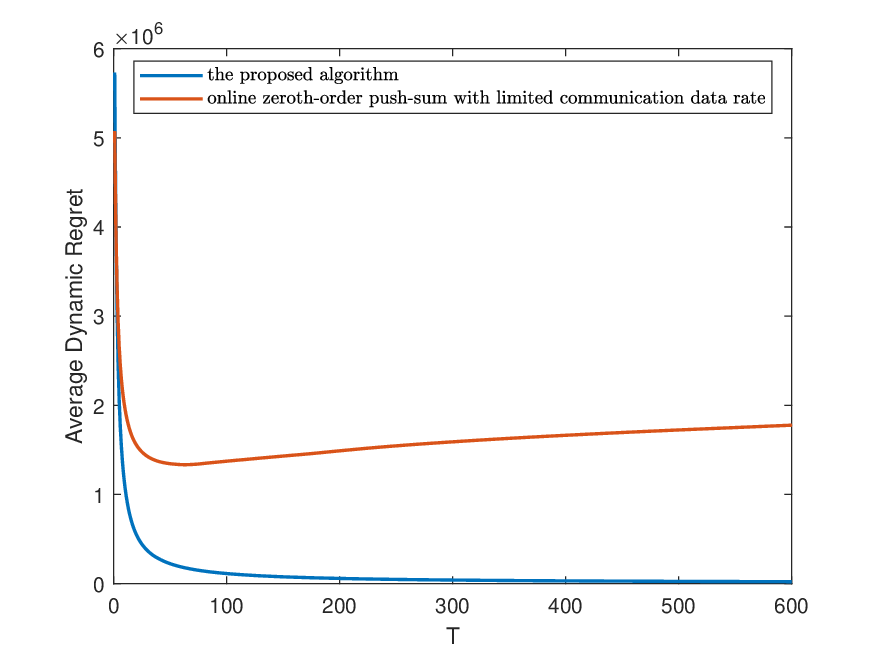}
		\caption{The comparison of the dynamic regret of the proposed algorithm and online zeroth-order push-sum algorithm with limited communication data rate.}
		\label{fig2}
	\end{figure}
	\begin{figure}[h]
		\centering
		\includegraphics[scale=0.63]{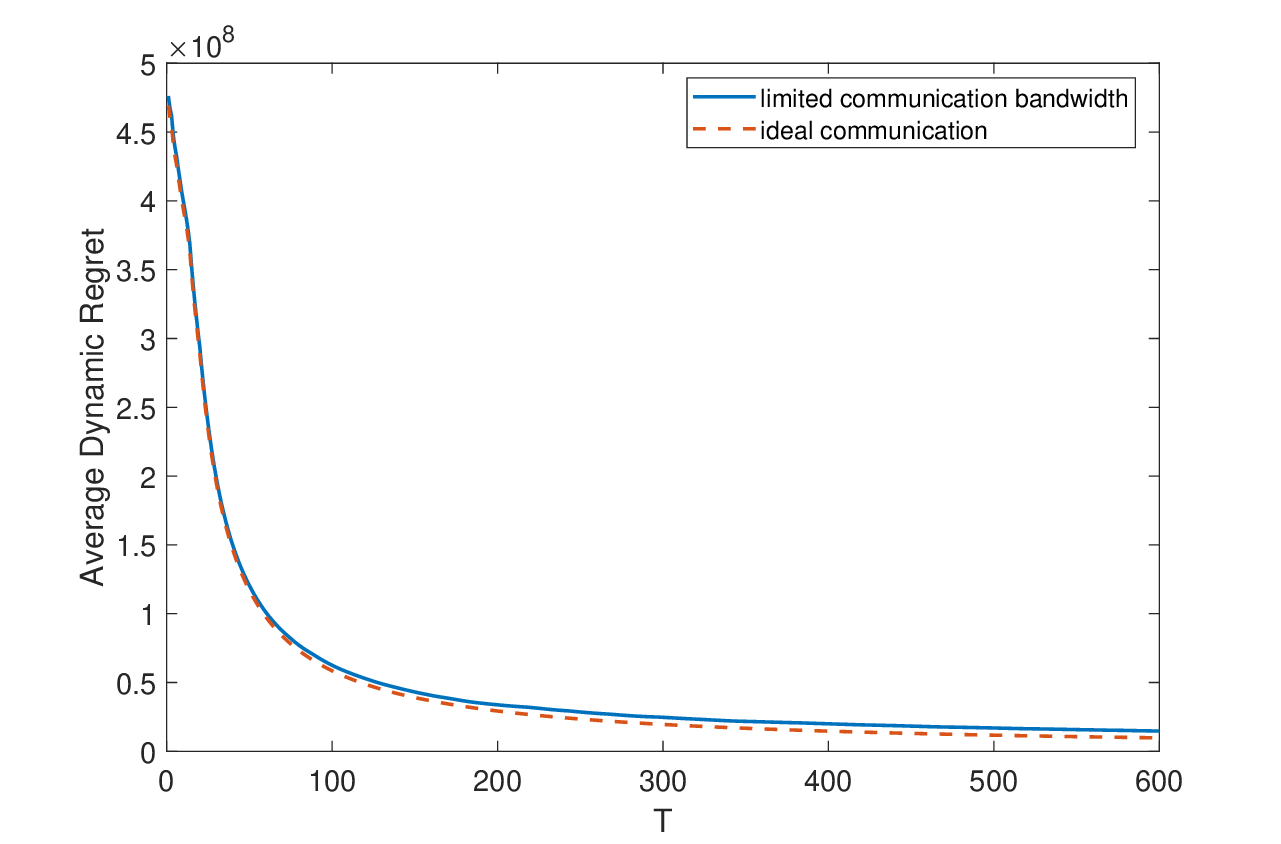}
		\caption{The comparison of the dynamic regret of the proposed algorithm with limited communication data rate and ideal communication.}
	\end{figure}
	\begin{figure}[h]
		\centering
		\includegraphics[scale=0.63]{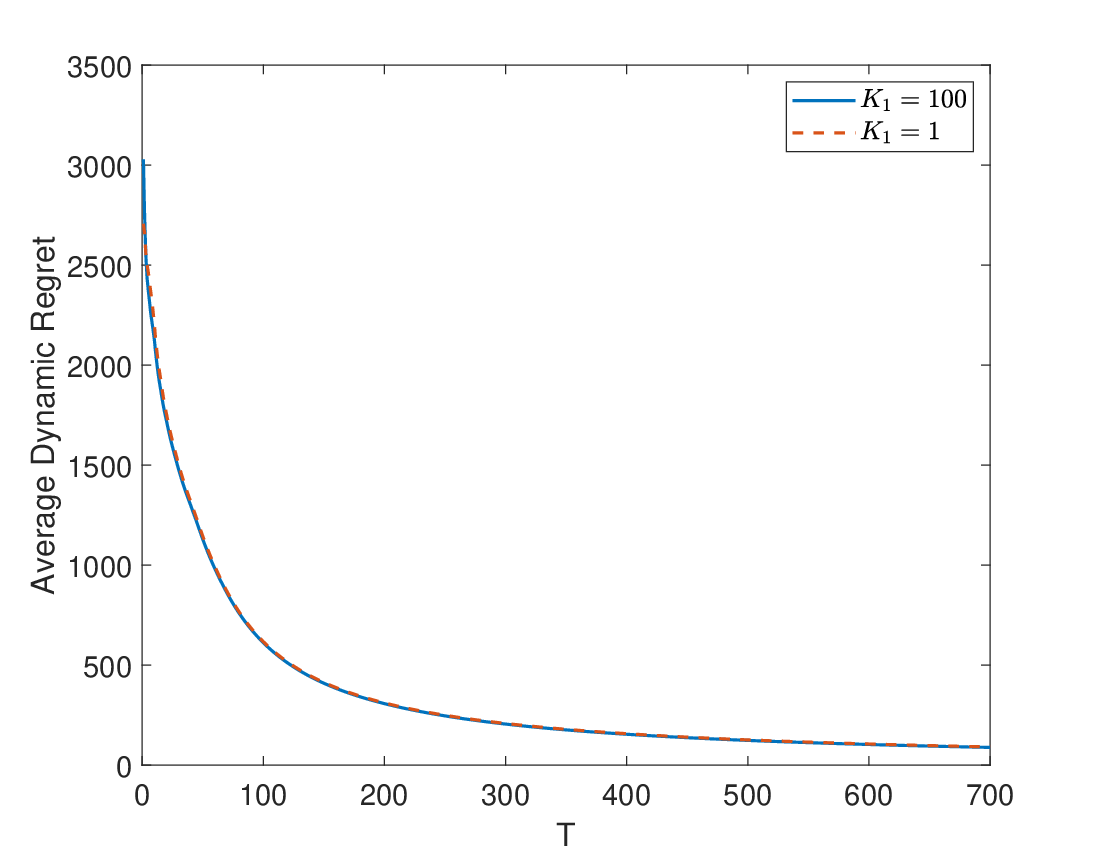}
		\caption{The comparison of the dynamic regret of the proposed algorithm when $K_1$ is different.}
	\end{figure}
	\begin{figure}[h]
		\centering
		\includegraphics[scale=0.63]{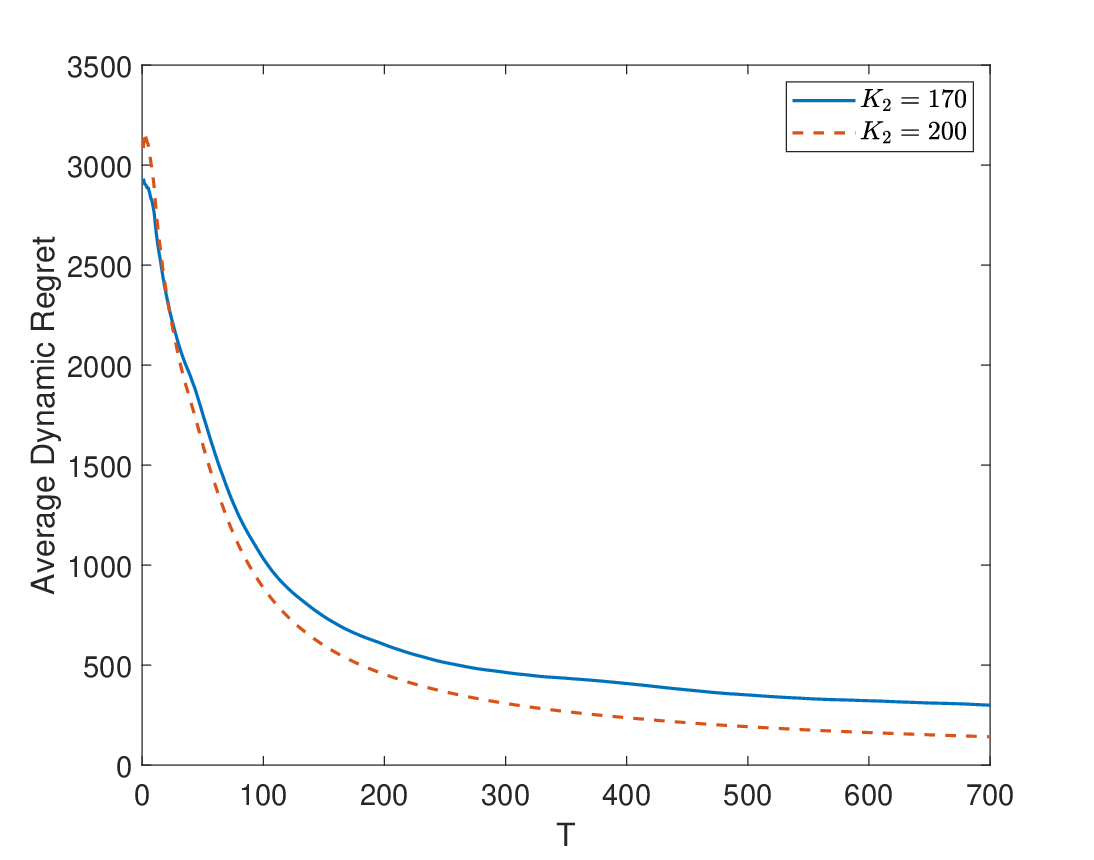}
		\caption{The comparison of the dynamic regret of the proposed algorithm when $K_2$ is different.}
	\end{figure}
	\begin{figure}[h]
		\centering
		\includegraphics[scale=0.63]{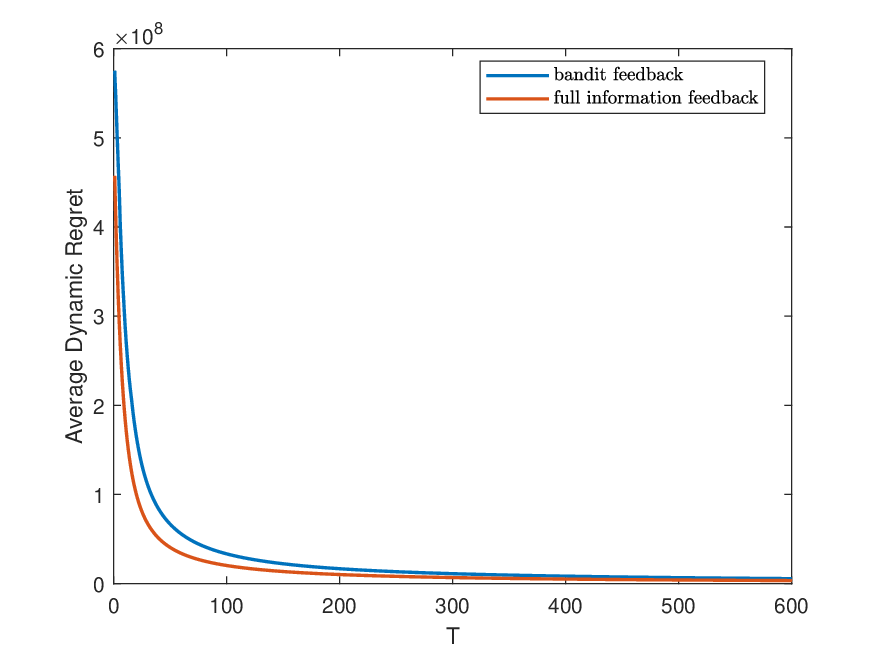}
		\caption{The comparison of the dynamic regret of the proposed algorithm under zeroth-order and first-order optimization.}
	\end{figure}

	

	\section{Conclusion}
	
	We studied online distributed zeroth-order optimization with constraints and limited communication data rate. We proposed an online distributed zeroth-order optimization algorithm to support information exchange over unbalanced directed networks and adapt to time-varying optimization environments. We established sufficient conditions on the quantization levels to guarantee quantizers' unsaturation and derived an upper bound on the expected dynamic regret, showing the algorithm's ability to track time-varying optimal solutions. A numerical simulation validated the theoretical results. Future work will focus on extending the algorithm to networks with communication delays and time-varying topologies, as well as deriving tighter dynamic regret bounds and improving the trade-off between communication costs and optimization performance.

		\renewcommand{\refname}{References}
	\appendix
	
	\section{Necessary Lemmas}
	
	\begin{lemma}\label{lemma1}(\cite{27})
		If Assumption \ref{AS3} holds, we have $$\|R^t-\hat\pi\|\leq \Lambda \gamma^t, \|C^t-\hat{u}\|\leq \Lambda \gamma^t,$$
		where $\hat{\pi}$  and $\hat{u}$ are matrices of the order $Nm$, $\hat{\pi}=(\textbf{1}\pi^T)\otimes I, \pi^T\hat R=\pi^T, \textbf{1}^T\pi=1, \hat{u}=(u\textbf{1}^T)\otimes I, \hat Cu=u,$ and $\textbf{1}^Tu=1$.
	\end{lemma}
	\begin{lemma}
		\label{lemma:two-point}
		If Assumptions \ref{B2} and \ref{AS1}  hold, then 
		\begin{enumerate}
			
			\item[(i)] {(Unbiasedness)}
			For any fixed $x\in\mathbb{R}^d$,
			\begin{equation}
				\mathbb{E}_{u_{i,t}}\left[
				\hat{\nabla}_2 f_{i,t}(x,u_{i,t},\delta_t)
				\right]
				=\nabla\hat f_{i,t}(x).
			\end{equation}
			Moreover, let $\{\mathcal F_t\}_{t\geq 0}$
			be the filtration generated by all random
			variables up to time $t$.
			If $X_t$ is an $\mathcal F_{t-1}$-measurable
			random vector and $u_{i,t}$ is independent
			of $\mathcal F_{t-1}$, then
			\begin{equation}
				\mathbb E\left[
				\hat{\nabla}_2 f_{i,t}
				(X_t,u_{i,t},\delta_t)
				\mid\mathcal F_{t-1}
				\right]
				=\nabla\hat f_{i,t}(X_t).
			\end{equation}

			\item[(ii)] {(Smoothing bias)}
			\begin{equation}
				\|\nabla \hat{f}_{i,t}(x) - \nabla f_{i,t}(x)\| \leq L \delta_t, \quad \forall x \in \mathbb{R}^d.
			\end{equation}
			
			\item[(iii)] {(Boundedness)}
			\begin{equation}
				\|\hat{\nabla}_2 f_{i,t}(x_{i,t},u_{i,t},\delta_t)\| \leq mM.
			\end{equation}
		\end{enumerate}
	\end{lemma}

\begin{IEEEproof}
	The unbiasedness property for any fixed
	$x\in\mathbb R^d$ follows from the
	spherical smoothing identity. For the conditional unbiasedness, let
	$X_t$ be $\mathcal F_{t-1}$-measurable.
	Since $u_{i,t}$ is independent of
	$\mathcal F_{t-1}$, the conditional
	distribution of $u_{i,t}$ given
	$\mathcal F_{t-1}$ coincides with its
	unconditional distribution. Therefore, $\mathbb E\left[
		\hat{\nabla}_2 f_{i,t}
		(X_t,u_{i,t},\delta_t)
		\mid\mathcal F_{t-1}
		\right]
		=\left.
		\mathbb E_{u_{i,t}}\left[
		\hat{\nabla}_2 f_{i,t}
		(x,u_{i,t},\delta_t)
		\right]\right|_{x=X_t}
		=\nabla\hat f_{i,t}(X_t).$ The smoothing bias bound follows from
	the Lipschitz continuity of the gradient
	in Assumption \ref{AS1}, while the
	boundedness property follows from
	Assumption \ref{B2}.
\end{IEEEproof}

	\end{document}